\documentclass[aps,
prx,
twocolumn,
reprint,
noeprint,
superscriptaddress,
amsmath,
amssymb,
]{revtex4-2}
\usepackage{graphicx}
\usepackage[caption=false]{subfig}
\usepackage{amsfonts, amsmath, amsthm, amssymb}
\usepackage{thmtools}
\usepackage{color}
\usepackage{bm,bbold}
\usepackage{physics}
\newcommand{\id}{\mathbb{1}}
\usepackage{mathrsfs}
\usepackage[colorlinks=true, allcolors=blue]{hyperref}
\usepackage{times}
\usepackage[dvipsnames]{xcolor}
\definecolor{outline}{HTML}{7B3FA0}
\usepackage{comment}

\usepackage{cleveref}

\newtheorem{theorem}{Theorem}
\newtheorem{proposition}{Proposition}

\newtheorem{lemma}{Lemma}
\newtheorem{corollary}{Corollary}

\begin{document}
\title{Interaction-protected entanglement}

\author{Stanis\l aw Sieniawski}
\email{sieniawski@cft.edu.pl}
\affiliation{ICFO-Institut de Ciencies Fotoniques, The Barcelona Institute of Science and Technology, Castelldefels (Barcelona) 08860, Spain}
\affiliation{Center for Quantum-Enabled Computing, Center for Theoretical Physics, Polish Academy of Sciences,
Aleja Lotników 32/46, 02-668 Warszawa, Poland}
\affiliation{Faculty of Physics, University of Warsaw, Pasteura 5, 02-093 Warszawa, Poland}

\author{Andrea Tononi}
\affiliation{Department de F\'isica, Universitat Polit\`ecnica de Catalunya, Campus Nord B4-B5, E-08034, Barcelona, Spain}
\affiliation{ICFO-Institut de Ciencies Fotoniques, The Barcelona Institute of Science and Technology, Castelldefels (Barcelona) 08860, Spain}

\author{Maciej Lewenstein}
\affiliation{ICFO-Institut de Ciencies Fotoniques, The Barcelona Institute of Science and Technology, Castelldefels (Barcelona) 08860, Spain}

\author{Guillem M\"uller-Rigat}
\email{guillem.muller@uj.edu.pl}
\affiliation{Faculty of Physics, Astronomy and Applied Computer Science, Jagiellonian University, ul. \L ojasiewicza 11, 30-348 Kraków, Poland.}
\affiliation{ICFO-Institut de Ciencies Fotoniques, The Barcelona Institute of Science and Technology, Castelldefels (Barcelona) 08860, Spain}

\date{\today}

\begin{abstract}
We investigate the detection of entanglement when subsystems interact and are subject to nonlocal dynamics during the measurement process. In particular, we introduce the concept of interaction-protected entanglement, showing that quantum correlations in the initial state can still be certified even in the presence of unknown dynamics between measurement events. This framework relaxes a central assumption in entanglement detection, namely, that subsystems remain decoupled throughout the experiment. For bipartite systems, we develop a protocol in which Alice and Bob perform sequential measurements in Haar-random conjugate bases or projective 3-designs to witness interaction-protected entanglement. The protocol applies to quantum states of arbitrary dimensions and is particularly suited to maximally entangled states. Remarkably, it can also detect interaction-protected entanglement in a broad class of states, including entangled states of Schmidt rank two. Finally, we extend our framework to multipartite systems and demonstrate its use to low-energy states of the Heisenberg spin chain.
\end{abstract}

\maketitle

\section{Introduction}

Quantum entanglement is one of the defining features of quantum
mechanics and a fundamental resource for quantum information
processing~\cite{horodecki2009,horodecki1996,schwinger1960, Peres1995}. Its experimental certification from entanglement witnesses is therefore a central task in
quantum technologies \cite{guhne2009,friis2019,lewenstein2000}. Conventionally, entanglement witnesses rely on correlations obtained from local measurements performed on distant subsystems, which remain decoupled during the measurement process. Under these conditions, no additional correlations are built through direct interactions between the subsystems during measurement, allowing the observed correlations to be attributed to quantum correlations already present in the shared initial state. This assumption, however, is not always satisfied in realistic
quantum systems. In many-body platforms, such as trapped ions \cite{turchette1998, jurcevic2014},
cold atoms~\cite{Lewenstein2012}, and solid-state systems \cite{blais2021,burkard2023}, the subsystems being
measured can remain coupled throughout the measurement sequence. Consequently, interactions occurring between
measurement events may generate additional correlations,
potentially mimicking those ordinarily attributed to quantum entanglement. This raises a fundamental question: can one certify entanglement in an initial quantum state
without assuming that the subsystems remain non-interacting
until their measurements are completed?

Addressing this question requires distinguishing correlations
originating from the initial state from those generated by the dynamics between the measurement events. This distinction can be formalized in spatiotemporal scenarios, where measurements
performed at different times are coupled by a quantum
channel describing the evolution of the global system. Such scenarios
have attracted considerable attention through the development
of frameworks including process matrices and density matrices
in time, also known as pseudo-density matrices
~\cite{fitzsimons2015,fullwood2022,oreshkov2012,
chiribella2009a,Costa2018}. These approaches provide a
systematic description of temporal and spatiotemporal
correlations and have enabled the extension of static quantum properties, such as entanglement or Bell nonlocality, to the temporal scenario~\cite{fritz2010,liu2025a,zhao2018,
milekhin2025,bou2026,tononi2025,muller-rigat2026}.  While these approaches focus primarily on characterizing the
dynamics, our aim is
to establish whether entanglement was present before the
evolution began. In this setting, observed correlations may arise not only from initial-state entanglement but also from the subsequent interaction, making conventional entanglement witnesses insufficient to certify the quantum properties of the initial state.

In this work, we introduce the notion of \emph{interaction-protected entanglement}, where entanglement
in an initial state is certified through measurement statistics
that cannot be reproduced by any initially separable state under an arbitrary inter-measurement channel. We assume that all communication from Alice to Bob takes place through this channel, which is memoryless, fixed and independent of Alice's measurement choices and actions on her subsystem. We consider a bipartite scenario involving two parties, Alice and Bob, who perform measurements on their respective subsystems within a causal framework~\cite{ried2015, chaves2015}, with Alice performing her measurement before Bob. 
We prove that, for an initial product state, any set of local projective measurements performed by Alice and Bob can be mapped onto a purely temporal setting in which Alice's subsystem undergoes sequential local measurements. 
This result is used later to provide a certification protocol to rule out the separability of the initial state by data obtained from randomized measurements. While randomized measurements have previously been proposed as a tool for witnessing conventional quantum entanglement \cite{liu2023,wyderka2023} and temporal correlations without spatial explanation~\cite{liu2025}, our results generalize the use of random measurements to witness interaction-protected entanglement. The witness applies to bipartite states of arbitrary dimensions and is tailored to maximally entangled initial states. Nevertheless, it detects the initial entanglement of other less entangled states, which we also characterize. For the simplest case of two qubits, it recovers a temporal version of the singlet fraction entanglement witness~\cite{horodecki1999}, which is generalized to multi-qubit systems~\cite{guhne2005}.

The manuscript is organized as follows. In Section~\ref{sec:preliminaries}, we introduce the scenario and some useful lemmas. In Section~\ref{sec:2-qubits}, we present the two-qubit result.
In Section~\ref{sec:bipartite}, we present the main theorem which bounds the score in a certain game for separable initial states for two-qudit systems of arbitrary dimensions.
In Section~\ref{sec:multipartite} we extend part of the results to multipartite systems.

\section{Measurement scenario with interaction} 
\label{sec:preliminaries}

\begin{figure}[t!]
  \centering
  \def\svgwidth{\columnwidth}
  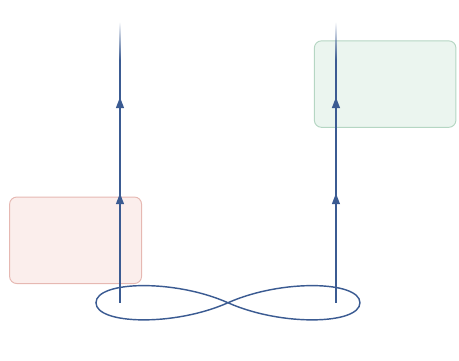
  \caption{Diagram of the spatiotemporal scenario.
  Alice measures her subsystem first, then the post-measurement state is transformed according to a general channel $\mathcal{C}$ implementing time evolution and Bob measures his subsystem at a later time. Can Alice and Bob notice that they initially shared an entangled state, even if an unknown channel acts between the measurements?}
  \label{fig:scenario}
\end{figure}

Let us consider two agents, Alice and Bob, who are separated in space and share a density matrix $\rho\in \mathcal{B}(\mathcal{H}_1 \otimes \mathcal{H}_2)$. Alice measures first the observable $A$ and finds outcome $a$.
Her measurements must be projective $\pi_a^A = \ketbra{a}{a}$ and the measurement is instantaneous and performed on the initial state.
This event occurs with probability $\mathcal{P}_a(A) =  \mathrm{Tr}[(\pi_a^A \otimes \mathbb{1})\rho]$ and projects the state onto $\rho_{a}^A = (\pi_a^A \otimes \mathbb{1})\rho (\pi_a^A \otimes \mathbb{1})/\mathcal{P}_a(A)$. 
Next, the post-measurement state evolves according to a general quantum channel $\mathcal{C}$. This includes, as a specific case, time evolution during time $t$ according to a Hamiltonian $H$, $\mathcal{C}(\cdot) = e^{-itH}\cdot e^{itH}$.
The channel cannot depend on the measurement setting of Alice -- the evolution depends only on the post-measurement state.
The resulting state $\mathcal{C}(\rho_{a}^A)$ is measured by Bob, who finds outcome $b$ for observable $B$.
Bob's measurement choice is independent of Alice's, i.e. the only information transmitted between them is in the evolved post-measurement state.
The probability for this event to occur conditioned on Alice's result is $P_{b|a}(B|A) = \mathrm{Tr}[(\mathbb{1}\otimes\pi_b^B)\mathcal{C}(\rho_{a}^A)]$. The joint probability for such a process is therefore, $\mathcal{P}_{ab}(A,B) = \mathcal{P}_a(A)P_{b|a}(B|A)$, which can be expressed as:
\begin{equation}
    \begin{split}
        \label{eq:channel-spatio-temporal-prob}
        \mathcal{P}_{ab}(A,B) = \mathrm{Tr}[(\pi_a^A\otimes\mathbb{1})\mathcal{C}^\dagger(\mathbb{1}\otimes\pi_b^B)(\pi_a^A\otimes\mathbb{1})\rho],
    \end{split}
\end{equation}
where $\mathcal{C}^\dagger$ is the adjoint channel, which is unital $\mathcal{C}^\dagger(\mathbb{I}) = \mathbb{I}$.
We also assume that subsequent measurement rounds are independent.

In Fig. \ref{fig:scenario}, we display the protocol described above in space and time. If the channel is the identity map $\mathcal{C} = \rm{Id}$, the conventional correlator is recovered, $\mathcal{P}_{ab}(A,B) = \mathrm{Tr}[\pi_a^A\otimes \pi_b^B\rho]$. On the other hand, the signalling nature of $\mathcal{C}$ can be witnessed by the violation of the non-signalling constraint  
\begin{equation}
\label{eq:nonsign}
    \sum_a \mathcal{P}_{ab}(A,B) =\mathcal{P}_{b}(B) := \mathrm{Tr}[\mathcal{C}^\dagger(\mathbb{1}\otimes\pi_b^B)\rho]
\end{equation}

Let us now consider that $A,B$ are  observables with outcomes $a,b\in \{\pm1 \}$ (such as the Pauli matrices $X,Y,Z$ for a qubit), then the sequential expectation value $\langle AB \rangle = \sum_{a,b\in \{\pm1\}}ab\mathcal{P}_{ab}(A,B)$ can be expressed as~\cite{fritz2010}:
\begin{equation}
\label{eq:expvalC}
    \langle AB \rangle = \Re{\mathrm{Tr}[(A\otimes \mathbb{1})\mathcal{C}^\dagger[(\mathbb{1}\otimes B )]\rho]},
\end{equation}
where $A = \pi_{+1}^{A}- \pi_{-1}^{A},  B = \pi_{+1}^{B}- \pi_{-1}^{B}$. Note that if $\mathcal{C}$ is the identity channel ($\rm{Id}$),~\eqref{eq:expvalC} returns the conventional spatial correlator~$ \langle AB \rangle = \mathrm{Tr}[A\otimes B\rho] $.

In this work, we introduce the notion of \emph{interaction-protected entanglement}, which refers to initial states $\rho$ from which one can find a set of observables for Alice and Bob whose measurement statistics
$\{\mathcal{P}_{ab}(A,B)\}$ (or correlators $\{\langle AB\rangle\}$)
cannot be reproduced by any separable state,
\begin{equation}
\label{eq:bisep_state}
    \rho_{\mathrm{SEP}} =
    \sum_k p_k \ketbra{\psi_k} \otimes \ketbra{\phi_k},
\end{equation}
where $p_k$ is a probability distribution, even when an arbitrary quantum channel $\mathcal{C}$ is
allowed to act between the measurements. The goal is to develop entanglement witnesses~\cite{lewenstein2000,Lewenstein2001} to detect such states. \\

We start by noting that, for separable initial states, the correlators~\eqref{eq:channel-spatio-temporal-prob} can be mapped to a single-system (of dimension equal or larger than Alice's and Bob's) that is measured sequentially.
\begin{lemma}
\label{thm:simple_p}
    If the measurement statistics $\mathcal{P}_{ab}(A,B) $~\eqref{eq:channel-spatio-temporal-prob} are derived for an initial pure product state $\rho = \ketbra{\psi} \otimes\ketbra{\phi}$, then there exists a single-system quantum channel $\tilde{\mathcal{C}}$, which depends on $\ket{\phi}$, such that
    \begin{equation}
      \label{eq:prob_single}
        \mathcal{P}_{ab}(A,B)  = \bra{\psi}\pi_a^A\tilde{\mathcal{C}}^\dagger(\pi_b^B)\pi_a^A\ket{\psi}.
    \end{equation}
    where $\tilde{\mathcal{C}}$ is a quantum channel.
\end{lemma}

\begin{proof}
Suppose that the channel $\mathcal{C}$ has the Kraus decomposition $\mathcal{C}(\cdot) = \sum_i K_i\cdot K_i^\dagger$. Then, for $\tilde{C}(\cdot) = \sum_{i,j}\tilde{K}_{ij}\cdot \tilde{K}^\dagger_{ij}$, where $\tilde{K}_{ij} = (\bra{j}\otimes\id)K_i(\id\otimes\ket{\phi})$, the expression \eqref{eq:prob_single} agrees with the definition of $\mathcal{P}_{ab}(A,B)$ given in \eqref{eq:channel-spatio-temporal-prob}. Finally, we verify that the effective channel $\tilde{C}$ is trace-preserving: $\sum_{i,j} \tilde{K}_{ij}^\dagger \tilde{K}_{ij} = (\mathbb I_A\otimes\langle\phi|)
\left(\sum_iK_i^\dagger K_i\right)
(\mathbb I_A\otimes|\phi\rangle) = \mathbb I_A $. 
\end{proof}

\begin{figure}[t]
  \centering
  \subfloat[\label{fig:left}]{%
  \def\svgwidth{0.33\columnwidth}
  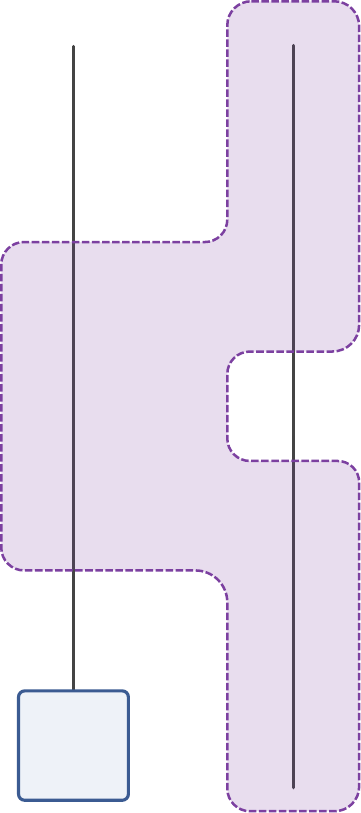}
  \hskip 1.5cm
  \subfloat[\label{fig:right}]{%
    \def\svgwidth{0.33\columnwidth}
  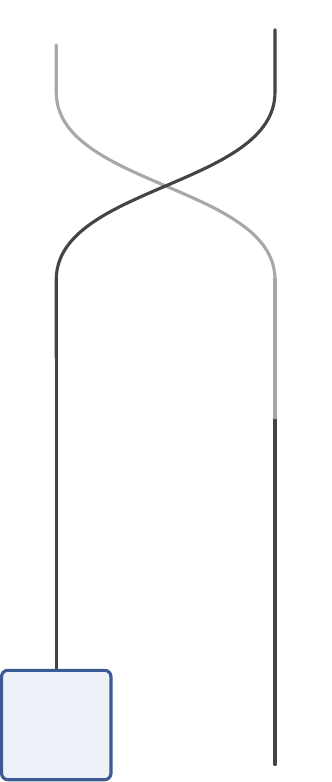}
  \caption{The intuitive picture of the spatiotemporal scenario with product initial state and the single-body temporal scenario equivalence. $(a)$ diagrammatic representation of Lemma~\ref{thm:simple_p} for a unitary channel $\mathcal{C} = U\cdot U^\dagger$. $(b)$ Diagram showing the evolution of the joint system starting with a separable state. Bob's state is taken to play the role of the environment in the single-body scenario, possibly controlling the evolution, but not being read.
  The initial state of Alice is moved (swapped) into Bob's register which gives the single-body-like structure.}
  \label{fig:single-psep-equivalence}
\end{figure}

In Fig. \ref{fig:single-psep-equivalence}, we display the equivalence proven in Lemma \ref{thm:simple_p} diagrammatically (panel $(a)$), while in panel $(b)$ we display a similar diagram about how the state of the system changes in the course of the measurements (cf. Fig~\ref{fig:scenario}).
A similar result to the previous lemma holds for the expectation values~\eqref{eq:expvalC}:
\begin{corollary}
\label{thm:simple_ev}
     If the expectation value $\langle AB \rangle$~\eqref{eq:expvalC} is derived from an initial pure product state $\rho = \ketbra{\psi}\otimes\ketbra{\phi}$, then there exists a single-system quantum channel $\tilde{\mathcal{C}}$, which depends on $\ket{\phi}$, such that 
     \begin{equation}
     \label{eq:ev_sep}
         \langle AB\rangle = \Re{\bra{\psi}A\tilde{\mathcal{C}}^\dagger(B)\ket{\psi}},
     \end{equation}
      where $\tilde{\mathcal{C}}$ is a quantum channel.
\end{corollary}
\begin{proof}
    The proof is analogous to that of Lemma~\ref{thm:simple_p}.
\end{proof}

From the previous Lemma \ref{thm:simple_p} and Corollary \ref{thm:simple_ev}, it is clear that the convex hull of probabilities/expectation values of the form \eqref{eq:prob_single}/\eqref{eq:ev_sep} over both the channel $\tilde{\mathcal{C}}$ and the state $\ketbra{\psi}$ contains all possible statistics that can be reproduced by an initial separable state and an arbitrary channel $\cal C$ between the measurements. However, note that such a set of sequential statistics which can be explained by an initial separable state might be non-convex~\cite{Mao2022}.
Although it is convex for different initial states and the same channel, for different channels it might not be.
It makes sense to consider the convex hull so as to allow for the parties and environment to share some classical randomness.
Here, we construct witnesses for such a set, which would exclude that certain observed statistics can be explained by an initial separable state regardless of $\cal C$, including a convex combination of such data.    

\section{The two-qubit case}
\label{sec:2-qubits}

Before presenting the main results valid for bipartite systems of arbitrary dimension, we address the case of two qubits.
We reuse the idea from~\cite{zhao2018} to use a parametrization of single qubit channels to parametrize the achievable correlations.
All extremal qubit channels (up to unitary rotations before and after the channel) can be parametrized by two angles, which facilitates the subsequent analysis.  

\begin{lemma}[\cite{bethruskai2002}, this form~\cite{zhao2018}] 
\label{thm:qubitKraus}
Any qubit-qubit channel lies in the convex closure of channels given by $\tilde{\mathcal{C}}(\cdot) = K_{+}\cdot K_{+}^\dagger + K_{-}\cdot K_{-}^\dagger $, where the Kraus operators read
\begin{equation}
\begin{split}
    K_+ &= \cos(u/2)\cos(v/2)\id + \sin(u/2)\sin(v/2)\sigma_3\\
    K_- &= \cos(u/2)\sin(v/2)\sigma_1 + i \sin(u/2)\cos(v/2)\sigma_2,
\end{split}
\end{equation}
    with $\{\sigma_1, \sigma_2, \sigma_3\}$ an even permutation of the Pauli matrices $\{ X,Y,Z\}$.
\end{lemma}
\begin{proof}
For proof, see Thm.~4 and (18) in~\cite{bethruskai2002}.
\end{proof}

Below, we present a condition to witness the entanglement of the initial state $\rho$ from a set of expectation values (data).   
\begin{proposition}
\label{thm:2-qubits}
    If 
    \begin{equation}
    \label{eq:singlet2}
     S_1 := \langle X_1X_2\rangle +   \langle Y_1Y_2\rangle +  \langle Z_1Z_2\rangle < -3/2,           
    \end{equation}
    then, the data $\langle X_1X_2\rangle, \langle Y_1Y_2\rangle, \langle Z_1Z_2\rangle$ must originate from an entangled state regardless of inter-measurement interaction. 
\end{proposition}
\begin{proof}
From Lemma~\ref{thm:qubitKraus} and Corollary~\ref{thm:simple_ev}, we have that, up to permutations of $\{X,Y,Z \}$,
\begin{equation}
\begin{split}
    \langle X_1 X_2 \rangle &= \cos(u), \\
   \langle Y_1 Y_2 \rangle &= \cos(v), \\
     \langle Z_1 Z_2 \rangle &= \cos(u-v), \\
\end{split}
\end{equation}
which is, in fact, independent of Alice's reduced state $\ketbra{\psi}$ [see \eqref{eq:ev_sep}]. We consider its sum,  
\begin{equation}
        \label{eq:par-temp-correlator}
        \langle X_1 X_2+ Y_1 Y_2 + Z_1Z_2\rangle = \cos u + \cos v + \cos (u-v),
    \end{equation}
    which is invariant under permutations and whose minimum is achieved by $u= 4\pi/3, v = 2\pi/3$, leading to the announced bound $-3/2$.
\end{proof}
In general, the correlator $S_1 \geqslant -3$, where the lower bound is achieved by a singlet state $\rho = \ketbra{\Psi^-}{\Psi^-}$, $ \ket{\Psi^-} = \left(\ket{01} - \ket{10}\right)/\sqrt{2}$, with no evolution, i.e.~in the static scenario. Thus, the expectation values exhibited by the singlet $\langle X_1X_2\rangle = \langle Y_1Y_2\rangle = \langle Z_1Z_2 \rangle = -1$ cannot be simulated with a separable state even in the dynamical case, when the two qubits interact through an unknown channel $\mathcal{C}$ between the measurement events. On the other hand, the separability bound in the static scenario ($\mathcal{C} = \mathrm{id}$) is $-1$, which follows from the singlet fraction conventional entanglement witness~\cite{horodecki1999}.
Indeed, $X_1 X_2+ Y_1 Y_2 + Z_1Z_2 = \mathbb{I}-4\ketbra{\Psi^-} = 2\textrm{SWAP} - \mathbb{I}$ and for separable states $\bra{a}\bra{b}2\textrm{SWAP} - \mathbb{I}\ket{a}\ket{b} = 2|\langle a|b\rangle|^2 - 1 \geqslant -1$.
We conclude that data satisfying $-3/2\leqslant S_1<-1$ necessarily require quantum entanglement in the static scenario. However, this conclusion no longer holds in the more general scenario when the channel $\mathcal{C}$ is allowed.

It is natural to ask if $S_1<-1$ for an initial separable state implies, beyond mean values, the violation of the non-signalling principle~\eqref{eq:nonsign} for the correlators~\eqref{eq:channel-spatio-temporal-prob} involved. Consider $\rho = (\mathbb{1} + X)/2 \otimes [\mathbb{1}-(X+Z)/\sqrt{2}]/2$ and $\mathcal{C} = \mathrm{CNOT}$. Then, $S_1 = -\sqrt{2}<-1$, however neither of the correlations $\mathcal{P}_{ab}(X_1, X_2), \mathcal{P}_{ab}(Y_1, Y_2), \mathcal{P}_{ab}(Z_1, Z_2)$ ($a,b\in \{\pm 1\}$) violate~\eqref{eq:nonsign}, which provides a negative answer to the question. This fact highlights the usefulness of Proposition~\ref{thm:2-qubits}, as the nonlocal properties of the channel may remain hidden and not possible to diagnose from the observed correlations. However, $S_1 < -3/2$ ensures that quantum entanglement in the initial state $\rho$ is necessary regardless of whether the presence of the channel is witnessed by the violation of a non-signalling constraint or not. 

Next, by noting that change of local basis cannot generate entanglement, below we generalize the witness \eqref{eq:singlet2} in a basis-independent way. 
\begin{corollary}
\label{thm:qubits-rotated}
    Let 
    \begin{equation}
    \label{eq:de_gamma}
        \Gamma=
\begin{pmatrix}
\langle X_1X_2\rangle & \langle X_1Y_2\rangle & \langle X_1Z_2\rangle\\
\langle Y_1X_2\rangle & \langle Y_1Y_2\rangle & \langle Y_1Z_2\rangle\\
\langle Z_1X_2\rangle & \langle Z_1Y_2\rangle & \langle Z_1Z_2\rangle
\end{pmatrix}
    \end{equation}
    and $s_1\geqslant s_2\geqslant s_3\geqslant0$ its singular values, i.e. the eigenvalues of $\sqrt{\Gamma^T\Gamma}$. If 
\begin{equation}
S_{1,\min} = -s_1 -s_2+\mathrm{sign}[\mathrm{det}(\Gamma)]s_3 < -3/2,
\end{equation}
        then, the data $\Gamma$ must originate from an initial entangled state regardless of the channel $\mathcal{C}$ between the measurements.
\end{corollary}
\begin{proof}
    Note that one can substitute $\mathbf{J}_1=(X_1,Y_1,Z_1)$ by $O_1 \mathbf{J}_1$ for $O_1\in SO(3)$ and similar for Bob ($J_2,O_2$) in \eqref{eq:singlet2} also yields a valid witness as local operations do not change the entanglement of a state. In fact, \eqref{eq:singlet2} can be expressed as a bilinear form in $O_1, O_2$:
    \begin{equation}
        S_1 = \mathrm{Tr}(O_1\Gamma O_2^T) = \mathrm{Tr}(O_2^TO_1\Gamma),
    \end{equation}
    where $\Gamma$ is the matrix of expectation values defined in \eqref{eq:de_gamma}. From the previous equation, we see that only relative basis change $R:= O_2^T O_1\in  SO(3)$ matters. Thus, with a fixed initial state $\rho$, producing $\Gamma$, we can try to violate the witness by optimizing over the relative basis $R$, i.e. solve 
    \begin{equation}
      \min_{R\in SO(3)}\mathrm{Tr}(R\Gamma) =S_{1,\min}.
    \end{equation}
    Using the singular value decomposition of $\Gamma = U\mathrm{diag}({s_1, s_2, s_3})V^T$, the problem is equivalent to $S_{1,\min} = \min_{Q\in O(3)}\sum_i s_i Q_{ii}$, where $Q = V^TR U$. Next, note that $Q_{ii}\geqslant -1$ for $Q\in O(3)$ and $\det (Q) = \mathrm{sign}[\mathrm{det}(\Gamma)]$. Thus, if \(\det(\Gamma)\leqslant 0\), the optimal choice is \(Q=\mathrm{diag}(-1,-1,-1)\). Conversely, if \(\det(\Gamma)>0\), the choice \(Q=\mathrm{diag}(-1,-1,1)\) is feasible and optimal. 
\end{proof}
Changing the local bases leads to equivalent witnesses. For example, changing $(X_2, Y_2, Z_2)\mapsto  (-X_2, Y_2, -Z_2)$ in \eqref{eq:singlet2} leads to 
\begin{equation}
    S'_1 =  -\langle X_1X_2\rangle +   \langle Y_1Y_2\rangle - \langle Z_1Z_2\rangle < -3/2
\end{equation}
which, in the static scenario, is maximally violated by the maximally entangled state $\ket{\phi^+}=(\ket{00} + \ket{11})/\sqrt{2}$. From a geometric perspective, these inequalities define a convex sets in the space $\langle X_1X_2\rangle ,\langle Y_1Y_2\rangle,\langle Z_1Z_2\rangle$, which can be characterized using techniques based on the joint separable numerical range~\cite{Simnacher2021}.

Nonetheless, all these witnesses require precise measurement calibration: Alice’s and Bob’s measurements must be aligned along three mutually orthogonal axes, ${X,Y,Z}$. These experimental requirements can be avoided by a randomized measurement strategy. Since \(S'\) is invariant under the joint action of \(U\) on Alice and \(U^*\) on Bob, it can be measured by applying these local unitaries and averaging over them:   
\begin{equation}
\begin{split}
\label{eq:sprim_random}
    S_1' =& -3\int d\mu_{\rm Haar}(U) \langle U^\dagger X_1U\ U^T X_2 U^*\rangle = \\
    =&  3-6\int d\mu_{\rm Haar}(U) \mathcal{P}_{++}(U^\dagger X_1U, U^TX_2U^*) +\\
    &+ \mathcal{P}_{--}(U^\dagger X_1U, U^TX_2U^*),
\end{split}
\end{equation}
which follows from the bilinear twirling identity \cite{horodecki1999a}, which tells us that the Haar average can be evaluated by a finite unitary 2-design (or equivalently a spherical 2-design of Bloch vectors for a qubit). Indeed, the expectation values, can be expressed as $\langle AB \rangle = \mathrm{Tr}(A\otimes B R)$, for a suitable pseudo-density matrix, see e.g.~\cite{fitzsimons2015, fullwood2025}. Then, we use the identity $\int  d\mu_{\rm Haar}(U) (U \otimes U^*) (X\otimes X) (U \otimes U^*)^\dagger =(X \otimes X - Y \otimes Y + Z\otimes Z)/3$. Note that the formulation~\eqref{eq:sprim_random} only requires the correlation between Alice’s and Bob’s measurement bases, while the bases themselves are chosen randomly. In~\eqref{eq:sprim_random}, we express \(S'_1\) in terms of probabilities to make explicit that states violating this witness must exhibit strong outcome correlations across different measurement bases.  \\

\section{Bipartite systems of arbitrary dimensions}
\label{sec:bipartite}

\begin{figure}[t]
    \centering
    \def\svgwidth{\columnwidth}
    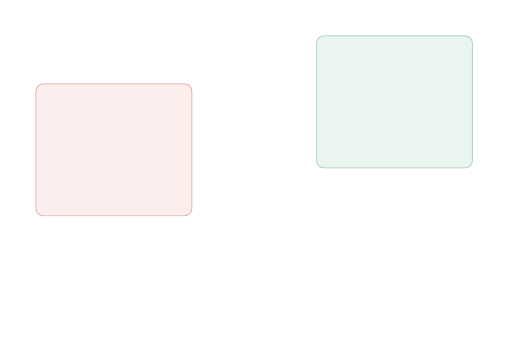
    \caption{The measurement setup of the outcome-matching game.
    Alice and Bob are given a Haar random unitary (or equivalently a measurement basis) conjugate to one another.
    They measure their state in their respective bases.}
    \label{fig:game}
\end{figure}

Motivated by the previous construction, we generalize the results to bipartite systems of arbitrary dimension $d$. To do so, in agreement with~\eqref{eq:sprim_random}  we consider a measurement scenario in which Bob measures in a local basis that is a complex conjugate (or transpose at the level of projectors) of Alice's basis.
Figure~\ref{fig:game} illustrates the matching-outcomes game, highlighting the correlations between Alice’s and Bob’s measurement bases.
Next, we define the matching probability:
\begin{equation}\label{eq:p-match}
    P_\textrm{match}(A) = \sum_a\mathcal{P}_{aa}(A,A^T).
\end{equation}
and its average with respect to the Haar measure: 
\begin{equation}\label{eq:game-value}
    L = \int d\mu_{\rm Haar}(U)  P_\textrm{match}(UAU^\dagger).
\end{equation}
We use the probabilities formulation $\mathcal{P}$ rather than expectation values $\langle\cdot\rangle$, since, for high-dimensional systems, there is no direct analogue of the qubit observables $\{X,Y,Z\}$ in the form of a Hermitian basis of dichotomic observables. In the static scenario, $L=1$ for 
the maximally entangled state $\ket{\Psi^+} = \frac{1}{\sqrt{d}}\sum_{i=1}^{d}\ket{i}\ket{i}$, which displays perfect correlations of the outcomes in any pair of conjugate bases. Indeed, for any basis $\{\ket{a}\}$, it can be written as:
\begin{equation}
    \ket{\Psi^+} = \frac{1}{\sqrt{d}}\sum_{a=1}^{d}\ket{a}\ket{a}^*,
\end{equation}
where $\ket{a}^*$ is the complex conjugate of $\ket{a}$ with respect to the computational basis. In fact $L$ can be viewed as a winning probability of a game where Alice and Bob team up to correlate their measurement outcomes if the only communication allowed is from Alice to Bob through the channel $\mathcal{C}$. 

Assuming the initial state is separable and using the construction from Lemma~\ref{thm:simple_p} we see that for them to always get the same outcome the channel $\tilde{\mathcal{C}}$ must conjugate the post-measurement states. Indeed, under these conditions, 
\begin{equation}
    \label{eq:P_match_clas}
    \mathcal{P}_{\rm match}(A) = \sum_a |\bra{\psi}\ket{a}|^2 \bra{a}^*\tilde{\mathcal{C}}(\ketbra{a})\ket{a}^*.
\end{equation}
Taking $\tilde{ \cal{C}}$ the transposition map $T$, one has $T(\ketbra{a}) = \ketbra{a}^*$, thus $\mathcal{P}_{\rm match}(A) = \sum_a |\bra{\psi}\ket{a}|^2 = \mathrm{Tr}(\ketbra{\psi}) = 1$ for any measurement $A$. So, $L=1$.
However, the transpose is not a valid quantum operation (it is not completely positive).
Thus, the maximal winning probability is expected to be $L<1$. Indeed, the optimal value is bounded away from the quantum value $1$, which is attained only if Alice and Bob share from the start an entangled state. The maximal value in the random conjugate basis game is derived and compared to the results for the static scenario in the following theorem.

\begin{theorem}
    \label{thm:cbt_value}
    The maximum value in the random conjugate basis game attained by separable initial state and general evolution is given by
    \begin{equation}\label{eq:L-star}
    L^\star=\left\{
    \begin{aligned}
        &\frac{3}{d+2},  &&d\leqslant5,\\
        &\frac{2(d+2\sqrt{d-1})}{(d+1)(d+2)}, \quad &&d\geqslant5,
    \end{aligned}\right.
    \end{equation}
    the two expressions coincide at $d=5$.
    The maximum entangled value is $1$.
    Thus, this test detects initial state entanglement independently of the inter-measurement channel for some initial entangled states.
\end{theorem}

\begin{proof}
Because of Lemma~\ref{thm:simple_p}, we only need to consider single-body probabilities [see also \eqref{eq:P_match_clas}]:
\begin{equation}
    P_{aa}(A,A^T) = \bra{a}\ketbra{\psi}\ket{a}\bra{a}^*\tilde{\mathcal{C}}(\ketbra{a}{a})\ket{a}^* 
\end{equation}
Now, using the fact that 
\begin{equation}\label{eq:choi-2nd-moment}
    \bra{a}^*\tilde{\mathcal{C}}(\ketbra{a}{a})\ket{a}^*=\Tr\left[ J(\ketbra{a}{a}^T\otimes\ketbra{a}{a}^T)\right],
\end{equation}
where $J$ is the Choi operator of $\mathcal{C}$, with the first space being the input space, we get
\begin{equation}
    P_\textrm{match}(A) = \sum_a\Tr\left[\ketbra{\psi}\otimes J(\ketbra{a}{a}\otimes\ketbra{a}{a}^T\otimes\ketbra{a}{a}^T)\right]
\end{equation}
We plug in \eqref{eq:choi-2nd-moment} into \eqref{eq:p-match} and then into the Haar average \eqref{eq:game-value}.
By symmetry, we get a term $d$ in front instead of the sum over the basis and
\begin{equation}
    d\Tr\left[(\ketbra{\psi} \otimes J)\int d\mu_\textrm{Haar}(\varphi)\ketbra{\varphi}{\varphi}\otimes\ketbra{\varphi}{\varphi}^T\otimes\ketbra{\varphi}{\varphi}^T\right]
\end{equation}
is equal to $L$. In addition, because this expression is invariant under $U\otimes U^*\otimes U^*$ conjugation and $U^*\otimes U^* J U^\textrm{T}\otimes U^\textrm{T}$ is a valid Choi operator, we can choose $\ketbra{\psi}=\ketbra{0}{0}$.
Thus,
\begin{equation}
    L = \Tr ( JW_0), \quad W_0 = \bra{0}_1\frac{d}{\binom{d+2}{3}}\left(\Pi_\textrm{sym}^{(3)}\right)^{T_{23}}\ket{0}_1,
\end{equation}
where $\cdot^{T_{23}}$ signifies transposition on the second and third subspace.
This allows us to write the maximisation of $L$ over the inter-measurement channel as an SDP:
\begin{equation}\label{eq:sdp-primal}
\begin{split}
  L^\star = &\;\max_{J}\, \Tr(J W_0) \\
  &\textrm{s.t.}\quad J \succcurlyeq 0,\quad \Tr_2 J = \id,
\end{split}
\end{equation}
where $ \Tr_2 J$ is the partial trace on the second (output) subspace.
In Appendix~\ref{app:SDP}, we present the solution of the SDP and obtain both $L^\star$, as announced in the theorem, and also the optimal channel, described by its Choi operator $J$. 
\end{proof}

The optimal entangled value is 1.
We can compute the ``static separable value" -- maximum value for no interaction and separable state.
If we choose the initial state $\ket{\Psi} = \ket{c}\otimes \ket{c}^*$ for some constant $\ket{c}$ the value is optimal for this class and equal to $2/(d+1)$.
Indeed,
\begin{equation}\label{eq:sep-value}
\begin{split}
    L&= d\Tr\left[\ketbra{\Psi}_{AB}\int d\mu_\textrm{Haar}(\varphi)\ketbra{\varphi}{\varphi}\otimes\ketbra{\varphi}{\varphi}^T\right]=\\
    &= \frac{2}{d+1}\bra{\Psi}\Pi_2^{T_2}\ket{\Psi} = \frac{1}{d+1}\bra{\Psi}(\id + \textrm{SWAP})^{T_2}\ket{\Psi} =\\
    &=\frac{1}{d+1}\bra{c}\bra{c}^*\left(\id + d\ketbra{\Psi^+}{\Psi^+}\right) \ket{c}\ket{c}^* = \frac{2}{d+1},
\end{split}
\end{equation}
where $\Pi_2^{T_2}$ is the partial transpose of the two-body symmetric subspace projector.
For $d$ large the ratio $L^\star\cdot (d+1)/2$ approaches 1, meaning that for higher dimensions the advantage of interaction compared to the standard separable scenario is negligible.

From the Choi-Jamiołkowski operators $J_1,J_2$ in equations \eqref{eq:solution-J1} and \eqref{eq:solution-J2} we can easily get the Kraus operators of the optimal channels -- the eigenvectors of a Choi operator are vectorised Krauses.
The action of respective effective channels acting in Alice's space are given by
\begin{equation}
\begin{split}
    &\tilde{\mathcal{C}}_1(\rho_A) = \frac{1}{2}\{\rho^T_A,\ketbra{0}{0}\} +\bra{0}\rho_A\ket{0}\frac{\id - \ketbra{0}{0}}{4}+\\
    &+\left(1-\frac{d+3}{4}\bra{0}\rho_A\ket{0}\right)\ketbra{0}{0},
\end{split}
\end{equation}
for $d\leqslant 5$, and
\begin{equation}
\begin{split}
    &\tilde{\mathcal{C}_2}(\rho_A) = \frac{1}{\sqrt{d-1}}\{\rho_A^T,\ketbra{0}{0}\}+\bra{0}\rho_A\ket{0}\frac{\id - \ketbra{0}{0}}{d-1} +\\
    &+ \left(1-\left(1+\frac{2}{\sqrt{d-1}}\right)\bra{0}\rho_A\ket{0}\right)\ketbra{0}{0},
\end{split}
\end{equation}
for $d\geqslant 5$.
Both channels are some approximations of transposition, restricted by the choice of the initial state $\ketbra{0}{0}$.

The presented channels are optimal when we assume the initial state is $\ketbra{0}{0}$.
For a different pure initial state, one obtains the optimal channels by exchanging $\ketbra{0}{0}\leftrightarrow \ketbra{\psi}{\psi}$ and changing the channel by unitary rotation on the input and conjugate on the output.

We noted before that if it would be physical, the optimal transformation would be the transposition map.
It is natural to ask how a channel implementing the approximate universal transpose would fare in this scenario.
Let the channel be the best structural physical approximation of the transposition map \cite{horodecki2002}:
\begin{equation}
    \tilde{C}(\rho_A)=\frac{1}{d+1}(\rho^T_A + \id).
\end{equation}
So, the value $L$ is computed as
\begin{equation}
    \begin{split}
        P_{aa}(A,A^T) &= \bra{a}\ketbra{\psi}\ket{a}\bra{a}^*\tilde{\mathcal{C}}(\ketbra{a}{a})\ket{a}^* =\\
        &=\frac{1}{d+1} \bra{a}\ketbra{\psi}\ket{a}\bra{a}^*(\ketbra{a}{a}^* + \id)\ket{a}^*,\\
        L &= \sum_a \bra{a}\ketbra{\psi}\ket{a}\frac{2}{d+1} = \frac{2}{d+1},
    \end{split}
\end{equation}
for any initial state $\ketbra{\psi}$.
This shows interaction implementing the approximate universal transposition does not pass enough useful information to fool the test.

The results above show that the maximally entangled state $\ket{\Psi^+}$ can be detected against separable initial states with interaction.
But we can see that there is significant freedom to choose the entangled state to certify.
Indeed any state that would exceed the maximal separable value $L^\star$ in the conjugate basis measurement can be certified in this way.
For pure states we can express this in the following way.
\begin{corollary}
    Any pure entangled state for which its Schmidt coefficients satisfy
    \begin{equation}\label{eq:schmidt-lower-bound}
    \sum_i\sqrt{\lambda_i} >\left\{
    \begin{aligned}
        &\sqrt{\frac{2d+1}{d+2}},  &&d\leqslant5,\\
        &\sqrt{\frac{d-2+4\sqrt{d-1}}{d+2}}, \quad &&d\geqslant5,
    \end{aligned}\right.
    \end{equation}
    can be detected against any separable initial state and any inter-measurement channel by a random conjugate (w.r.t. its Schmidt bases) bases game.
\end{corollary}

\begin{figure}[t]
  \centering
  \subfloat[\label{fig:triangle}]{%
    \includegraphics{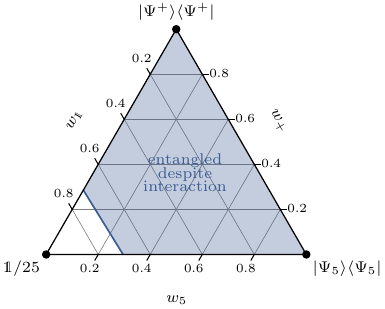}}
  \\
  \subfloat[\label{fig:werner-state}]{%
    \includegraphics{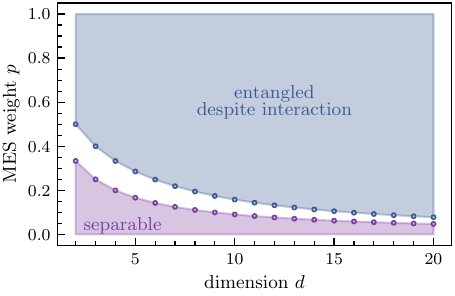}}
  \caption{Examples of states entangled despite interaction. Regions of states whose interaction-protected entanglement is certified with our game are shaded in blue. (a) Region plot for dimension $d=5$ with linear combinations $w_+\ketbra{\Psi_+}{\Psi_+} + w_5\ketbra{\Psi_5}{\Psi_5} + w_\id\id/25$ of the three corner states. The state $\ket{\Psi_5}$ was prepared in trapped ions in~\cite{hrmo2023}.  (b) Region plot of isotropic states $p\ketbra{\Psi^+}{\Psi^+} + (1-p)\id/d^2$, for different local dimensions and varying maximally entangled state weight $p$. For this family of states being separable is equivalent to having a positive partial transpose (PPT) as shown in purple. Such states are never protected with our game~\eqref{eq:ppt}.}
  \label{fig:protected-states}
\end{figure}

\begin{proof}
    Let the initial state be given by
    \begin{equation}
        \ket{\Psi} = \sum_i\sqrt{\lambda_i}\ket{ii},
    \end{equation}
    where $\ket{i}$ is the Schmidt basis on both subsystems and we take conjugation with respect to that basis.
    The value for the game in the static scenario is given by \eqref{eq:sep-value}
    \begin{equation}\label{eq:static-L}
    \begin{split}
    L =\frac{1}{d+1}\bra{\Psi}\left(\id + d\ketbra{\Psi^+}{\Psi^+}\right) \ket{\Psi}
    \end{split}
    \end{equation}
    Thus,
    \begin{equation}
        L = \frac{1+d|\langle \Psi^+|\Psi\rangle|^2}{d+1} = \frac{1+|\sum_i\sqrt{\lambda_i}|^2}{d+1}.
    \end{equation}
    So, the state is detectable if this value is over $L^\star$ meaning
    \begin{equation}
        \sum_i\sqrt{\lambda_i} > \sqrt{(d+1)L^\star-1}
    \end{equation}
    which after inputting \eqref{eq:L-star} gives the announced bound.
\end{proof}
Curiously, a Schmidt rank of 2 is enough to satisfy this constraint.
Indeed for a $\ket{\Psi^+}$ on any 2-dimensional subspace $\sum_i\sqrt\lambda_i = \sqrt{2}$, which is more than both lower bounds in \eqref{eq:schmidt-lower-bound}.
This means that low-dimensional entanglement can also be protected against a scenario involving arbitrarily high dimensional separable initial state and evolution.
Also, for mixed initial state if we change \eqref{eq:static-L}, we get the constraint for entanglement despite interaction:
\begin{equation}\label{eq:protected-mixed}
    \frac{1}{d+1}\left(1+\sum_{i,j}\bra{ii}\rho\ket{jj}\right) > L^\star.
\end{equation}
It is also easy to see that PPT (positive partial transpose) entangled states~\cite{peres1996,horodecki1996a,horodecki1997} cannot be detected by our game.
Indeed, if we assume $\rho^{T_2}\succcurlyeq 0$, then
\begin{equation}\label{eq:ppt}
    \frac{2}{d+1}\Tr \rho \Pi_2^{T_2} = \frac{2}{d+1}\Tr \rho^{T_2} \Pi_2 \leqslant \frac{2}{d+1}.
\end{equation}
To show which entangled states are protected we show results for some linear combinations of states in dimension $d=5$ in Fig.~\ref{fig:triangle} and the maximally entangled state mixed with white noise in Fig.~\ref{fig:werner-state}.
The state $\ket{\Psi_5} = (3\ket{00}+2\sum_{j>0}\ket{jj})/5$ is the state obtained in a pair of trapped ions \cite{hrmo2023}.
The authors report fidelity at 93.7(3)\% which is well above the threshold needed for interaction-protected entanglement.
The boundary in Fig~\ref{fig:triangle} is easily computed to be a line connecting $(w_\id,w_5,w_+)=(143/203,60/203,0)$ with $(w_\id,w_5,w_+)=(5/7,0,2/7)$.
The regions shaded in blue represent the states for which the condition \eqref{eq:protected-mixed} holds. Moreover, we note that the optimal winning probability is connected to the maximum teleportation fidelity from \cite{horodecki1999}.

If the initial state has any separable part, i.e. $\rho = \lambda\rho_\textrm{SEP} + (1-\lambda)\ketbra{\Psi}{\Psi}_\textrm{ENT}$ with $\lambda>0$ then the maximal value is also separated from $1$, because of linearity of the matching probability.
Indeed the optimal value is then bounded by
\begin{equation}
    L' \leqslant \lambda L(\rho_\textrm{SEP}) +  (1-\lambda)L(\ketbra{\Psi}{\Psi}_\textrm{ENT}) \leqslant \lambda L^\star + 1 -\lambda < 1.
\end{equation}

To construct the random conjugate bases test, we assumed Haar-randomness of the measurement bases, but this assumption is used in the proof only through the partial transpose of the `third moment' of the basis distribution, i.e. the average $\int d\mu_\textrm{Haar}(\varphi)\ketbra{\varphi}{\varphi}\otimes\ketbra{\varphi}{\varphi}^T\otimes\ketbra{\varphi}{\varphi}^T$.
These kinds of averages are used to define projective 3-designs -- probability distributions of unitaries with the same third moment as the Haar distribution.
Instead of implementing the Haar distribution of measurements we can use a unitary 3-design.
An example of it for $d=2^n$ are the $n$-qubit stabilizer states.

Moreover, measuring in stabilizer states bases is equivalent to measuring Pauli operators, generalising the result for two-qubit states in section \ref{sec:2-qubits}.
For a given set of commuting stabilizer generators ${g_1, \ldots ,g_n}$, we have a basis of stabilizer states, each stabilized by ${\pm g_1, \ldots , \pm g_n}$.
Namely, we can label the states with $s \in \{\pm 1\}^n$ such that
\begin{equation}
    g_i\ket{\psi_s} = s_i\ket{\psi_s}.
\end{equation}
Measuring matching probability in this basis and its conjugate is done by the operators
\begin{equation}
    M=\sum_s \ketbra{\psi_s}{\psi_s} \otimes \ketbra{\psi_s}{\psi_s}^*
\end{equation}
which, by denoting $s^x = s_1^{x_1}\cdot\ldots\cdot s_n^{x_n}, g^x = g_1^{x_1}\cdot\ldots\cdot g_n^{x_n}$ for $x \in \{0, 1\}^n$ and using the fact that $\ketbra{\psi_s}{\psi_s} = 1/2^n\sum_x s^xg^x$, we can rewrite as
\begin{equation}
\begin{split}
    M &= \frac{1}{4^n}\sum_{x,y}\left(\sum_ss^xs^y\right)g^x\otimes g^{*y} =\\
    &=\frac{1}{4^n}\sum_{x,y}2^n\delta_{xy} g^x\otimes g^{*y} =\frac{1}{2^n}\sum_{g\in S} g\otimes g^*,
\end{split}
\end{equation}
where $S$ is the Pauli subgroup generated by  ${g_1, \ldots ,g_n}$.
This means that the matching probability in this basis is given by
\begin{equation}
    P_\textrm{match} = \langle M \rangle = \frac{1}{2^n}\sum_{g\in S} \langle g\otimes g^*\rangle.
\end{equation}
Now, the average over all stabiliser bases is
\begin{equation}
    L = \frac{1}{2^n}\left(1 + \frac{1}{2^n+1}\sum_{h\in P_n}\langle h\otimes h^*\rangle\right) \leqslant L^\star,
\end{equation}
where $P_n$ is the set of Pauli strings without identity and the number of distinct Pauli operators is $2^{2n}-1$ with $2^n-1$ non-identity elements in each basis.
Meaning that
\begin{equation}
\begin{split}
     \sum_{h\in P_n}&\langle h\otimes h^*\rangle\leqslant (2^n+1) (2^n L^\star - 1) =\\
     &=\left\{
    \begin{aligned}
        &\frac{2(d^2-1)}{d+2}, &&d\leqslant 5,\\
        &\frac{d^2+4d\sqrt{d-1}-3d-2}{d+2},\quad &&d\geqslant 5.
    \end{aligned}\right.
\end{split}
\end{equation}

Because the optimal value of the game is bounded away from $1$, it suffices to consider approximate designs~\cite{kueng2015,webb2016,zhu2017}.
These are probability distributions (possibly with a finite support) that approximate the moments of the Haar measure in some norm.
For a general construction of approximate $t-$designs see Ref.~\cite{ambainis2007}.

For a sanity check we recover the two-qubit result of Proposition~\ref{thm:2-qubits}:
\begin{equation}
    L = \frac{1}{6}(3\id + \langle X_1X_2\rangle - \langle Y_1Y_2\rangle +\langle Z_1Z_2\rangle) \leqslant \frac{1}{6}\left(3+\frac32\right) = \frac{3}{4}.
\end{equation}
So the bound coming from qubit parametrisation indeed agrees with the conjugate bases game bound.
 In the next section, we present some generalizations to the multipartite setting.

\section{Multiqubit systems}
\label{sec:multipartite}

Let us now consider a system of $N$ qubits, in which Alice and Bob have access to one qubit at a time. After enough rounds of collecting statistics, they are able to infer the two-body expectation values of the form $\langle X_i X_j \rangle, \langle Y_i Y_j \rangle,  \langle Z_i Z_j \rangle$ for pairs of qubits $i,j$. We remark that, in practice, these two-body correlation functions are considerably easier to estimate than higher-order expectation values~\cite{Tura2014,Tura2019,Aloy2019}. In this scenario, we introduce witnesses to exclude the possibility that such data can be explained by an initial fully separable state 
\begin{equation}
\label{eq:full_separability}
    \rho = \sum_k p_k \bigotimes_i \ketbra{\psi_k^i},
\end{equation}
where $p_k$ is a probability distribution, even if arbitrary inter-measurement channels are allowed. If a state does not admit a decomposition as per~\eqref{eq:full_separability}, we say that $\rho$ is entangled.  Regarding the inter-measurement dynamics, we assume that each correlator of the form $\langle A_i B_j\rangle$ is affected by a quantum channel $\mathcal{C}_{ij}:
    \mathcal{B}(\mathcal{H}_i\otimes\mathcal{H}_j)
    \longrightarrow
    \mathcal{B}(\mathcal{H}_i\otimes\mathcal{H}_j),$ which describes the evolution between Alice's and Bob's measurements. As in the bipartite case, we assume that the channels $\mathcal{C}_{ij}$ do not depend on the specific observables that Alice is measuring. Following Alice's measurement outcome $a$, the normalized conditional state of qubits $i$ and $j$ is obtained by applying her measurement instrument and tracing out all other subsystems. Explicitly, it reads
\begin{equation}
    \rho_{ij}^{(a)}
    =
    \frac{
    (\pi_a^A\otimes\mathbb{1})\,
    \rho_{ij}\,
    (\pi_a^A\otimes\mathbb{1})
    }{
    \operatorname{Tr}\left[
    (\pi_a^A\otimes\mathbb{1})\,
    \rho_{ij}\,
    (\pi_a^A\otimes\mathbb{1})
    \right]
    },
\end{equation}
where $\rho_{ij}=\operatorname{Tr}_{\overline{ij}}(\rho)$ denotes the reduced state of qubits $i$ and $j$, and $\operatorname{Tr}_{\overline{ij}}$ traces out all subsystems except $i$ and $j$.

In the following, we treat the channels $\mathcal C_{ij}$ as independent and do not impose the compatibility constraints that would be required for them to arise from a single global quantum channel acting on the entire system. This relaxation enlarges the set of allowed inter-measurement dynamics and therefore leads to a valid, potentially more conservative, entanglement witness. Furthermore, the correlators are estimated in separate experimental runs: before each measurement sequence, the system is prepared in the same initial state. Thus, the measurements associated with different pairs $i,j$ are not performed sequentially on the same physical realization of the system.

We present a generalization of Proposition~\ref{thm:2-qubits} to this scenario.  
    \begin{proposition}
\label{thm:n-qubits}
    If 
    \begin{equation}
    \label{eq:singletN}
    \begin{split}
     \sum_{i=1}^{N} \langle X_iX_{i+1}\rangle +   \langle Y_iY_{i+1}\rangle +  \langle Z_iZ_{i+1}\rangle < -(3/2)N
    \end{split},           
    \end{equation}
    then, the data $\{ \langle X_iX_{i+1}\rangle, \langle Y_iY_{i+1}\rangle, \langle Z_iZ_{i+1}\rangle \}$ must originate from an initial entangled state regardless of the inter-measurement channel $\mathcal{C}$. 
\end{proposition}
\begin{proof}
    Let us define $S_i = \langle X_iX_{i+1}\rangle +   \langle Y_iY_{i+1}\rangle +  \langle Z_iZ_{i+1}\rangle$. The key to the proof is noticing that under an initial separable state, each $S_i$ can be bounded independently. Without loss of generality we can consider pure states $\rho = \ketbra{\psi}, \ket{\psi} = \bigotimes_{i}\ket{\psi_i}$. As $S_{i+1}$ does not depend explicitly on $\ket{\psi_{i+1}}$, this vector is used in $S_i$ to optimize the channel $\mathcal{C}$. Then, the bound on $S_i$ is given in Proposition~\ref{thm:2-qubits}. 
\end{proof}

The bound $-(3/2)N$, should be compared with the (full) separability bound $-N$. The quantum bound is the minimal energy of the Heisenberg chain under periodic boundary conditions, $(1-4\ln 2)N< -(3/2)N$.
Compare this bound to the separable bound for energy $-N$ and an entanglement witness for the standard spatial scenario in~\cite{toth2005,guhne2005}.
Thus, the statistics produced by ground states of such a model, and those with energy below the bound $-(3/2)N$ cannot be simulated by a fully separable state even if an unrestricted channel $\mathcal{C}$ (acting on the multipartite space) is applied between the measurements.
Instead of measuring the same operators at every edge, we can consider, in the spirit of Corollary~\ref{thm:qubits-rotated}, ``data-driven" measurements in any orthonormal bases with correct orientations $A_i,B_i,C_i$ and $A_j',B_j',C_j'$ and a correlator $S_{i,j} = \langle A_iA_j'\rangle +   \langle B_iB_j'\rangle +  \langle C_iC_j'\rangle$.
As mentioned before local unitaries transform any orthonormal bases into $X,Y,Z$, so violation of an analogous inequality certifies initial entanglement for the same reasons. 
Proposition~\ref{thm:n-qubits} may be extended to other topologies beyond the ring.
Moreover, we can consider any graph on the sites or set of edges connecting sites $i,j$ on which we measure the correlator $S_{i,j}$ with the lower bound possibly increasing due to less freedom of the choice of the initial state for every edge.

\section{Conclusions}
\label{sec:conclusions}

In this work, we introduce the notion of \textit{interaction-protected entanglement}, which refers to the ability to certify entanglement in an initial quantum state despite the subsystems interacting and undergoing global evolution throughout the course of the experiment. This idea provides a framework for relaxing some of the assumptions underlying conventional entanglement detection approaches, which rely on the subsystems remaining decoupled during the measurement sequence.

For a bipartite quantum system shared between Alice and Bob, we introduce a game in which the two parties aim to maximize the correlations between the outcomes of measurements in randomly chosen conjugate bases. The winning probability of such a game serves as an interaction-protected entanglement witness. This approach applies to arbitrary bipartite states of arbitrary dimensions. The witness is maximally violated by a maximally entangled state, but exhibits violation also for sufficiently entangled states of Schmidt rank two, demonstrating the robustness of our approach.
We demonstrate that an entangled state of two qudits of dimension 5 -- a target state of an experiment in trapped ions \cite{hrmo2023} shows interaction-protected entanglement. We also provide explicit representations of such entanglement witnesses that replace random measurements with measurements in projective 3-designs, as well as Pauli measurements in the case of two-qubit systems.
Finally, we extend the formalism to the multiqubit scenario, where analogous witnesses to detect entanglement of the initial state are discussed.

For future studies, it would be useful to determine how witness bounds are modified by physically-motivated constraints in the possible form of dynamics. Another promising direction would be to extend our framework to the certification of Bell correlations \cite{Tura2014, Baccari2019} in initial states within such a dynamical scenario.

\begin{acknowledgments}
We thank Karol Życzkowski for discussions.  
S. S. acknowledges the Center for Quantum-Enabled Computing project is carried out within the International Research Agendas programme of the Foundation for Polish Science co-financed by the European Union under the European Funds for Smart Economy 2021-2027 (FENG).
A.~T. acknowledges funding by the European Union under the Horizon Europe MSCA programme via the project 101146753 (QUANTIFLAC), and financial support by the Spanish Ministerio de Ciencia, Innovación y Universidades (grant PID2023-147469NB-C21, financed by MICIU/AEI/10.13039/501100011033 and FEDER-EU). G.~M. acknowledges financial support by the European Union under ERC Advanced Grant TAtypic, Project No. 101142236.
ICFO-QOT group acknowledges support from:
MCIN/AEI (PGC2018-0910.13039/501100011033, CEX2019-000910-S/10.13039/501100011033, Plan National STAMEENA PID2022-139099NB, I00, project funded by MCIN/AEI/10.13039/501100011033 and by the ``European Union NextGenerationEU/PRTR"; (PRTR-C17.I1), FPI); 
Fundació Cellex; Fundació Mir-Puig; Generalitat de Catalunya (European Social Fund FEDER and CERCA program; Barcelona Supercomputing Center MareNostrum (FI-2023-3-0024); EU funding (EU Horizon 2020 FET-OPEN QU-ATTO, 101168628, HORIZON-CL4-2022-QUANTUM-02-SGA, PASQuanS2.1).
\end{acknowledgments}

\section*{AI usage}
AI tools (Claude Sonnet 5.5, ChatGPT-6) were used for assistance in developing the formal proof of Thm.~1 and for assistance in sketching Figs.~\ref{fig:scenario}, \ref{fig:single-psep-equivalence}, \ref{fig:game}. 
All the results, proofs and text were written and checked by the authors.

\appendix

\section{Solution of the conjugate bases game SDP}
\label{app:SDP}

The optimal value $L^\star$ of the conjugate bases game for separable initial state is the solution of the following semidefinite program:
\begin{equation}\label{eq:sdp-primal-app}
\begin{split}
  L^\star = &\;\max_{J}\, \Tr(J W_0) \\
  &\textrm{s.t.}\quad J \succcurlyeq 0,\quad \Tr_2 J = \id.
\end{split}
\end{equation}
We choose to solve the dual SDP problem first, which has the form:
\begin{equation}\label{eq:sdp-dual}
\begin{split}
  q^\star = &\;\min_{Y}\, \Tr(Y) \\
  &\textrm{s.t.}\quad Y\otimes\id - W_0 \succcurlyeq 0.
\end{split}
\end{equation}
The exact form of $W_0$ is computed as
\begin{equation}
    W_0 = 3C_d\bra{0}_1\left(\Pi_\textrm{sym}^{(3)}\right)^{T_{23}}\ket{0}_1,
\end{equation}
with $C_d = d/[3\cdot\binom{d+2}{3}] = 2/(d+1)(d+2)$.
The symmetric projector is just a sum over permutations 
\begin{equation}
    \Pi_\textrm{sym}^{(3)} = (1/6)\sum_{\pi\in S_3}P_\pi,
\end{equation}
where
\begin{equation}
    P_\pi=\sum_{i_1i_2i_3}\ketbra{i_{\pi^{-1}(1)}i_{\pi^{-1}(2)}i_{\pi^{-1}(3)}}{i_1i_2i_3}.
\end{equation}
Computing for every permutation and setting $P_0=\ketbra{0}{0}$, we get
\begin{equation}
\begin{split}
    W_0&=\frac{C_d}{2}\big[P_0\otimes\id+\id\otimes P_0 + \textrm{SWAP} +\\
    &+\textrm{SWAP}(P_0\otimes\id+\id\otimes P_0)\big],
\end{split}
\end{equation}
simplifying to
\begin{equation}
    W_0 = C_d\left(\Pi_\textrm{sym}^{(2)} + 2\Pi_\textrm{sym}^{(2)}(\id\otimes P_0)\Pi_\textrm{sym}^{(2)}\right).
\end{equation}

If we take a unitary $U$ such that $U\ket{0} = e^{i\theta}\ket{0}$, then $[W_0,U] = 0$.
At the same time unitary conjugation does not impact the trace or positivity, thus instead of $Y$ we can consider $UYU^\dagger$ yielding the same trace.
Moreover, one optimal $Y$ is the Haar average of all unitary conjugations of this form, which has the block form: $Y = y_0P_0 + y_1(\id-P_0)$, with its trace given as $y_0 +(d-1)y_1$.
The spectrum of $W_0$ is as follows $\ket{00}$ with eigenvalue $3C_d$, vectors of form $(\ket{0j}+\ket{j0})/\sqrt{2}, j\geqslant1$ with eigenvalue $2C_d$, vectors of form $(\ket{kj}+\ket{jk})/\sqrt{2}, j,k\geqslant1$ with eigenvalue $C_d$, and antisymmetric vectors with eigenvalue 0.
This allows us to consider the dual SDP in blocks.
The $\ket{00}$ subspace gives the constraint $y_0 \geqslant 3C_d$, $\ket{0j},\ket{j0}$ gives $\begin{bmatrix}
    y_0&0\\0&y_1
\end{bmatrix} \succcurlyeq C_d\begin{bmatrix}
    1&1\\1&1
\end{bmatrix}\Leftrightarrow (y_0-C_d)(y_1-C_d)\geqslant C_d^2$ and $\ket{kj},\ket{jk}$ gives $y_1\geqslant C_d$.

\begin{equation}
\begin{split}\label{eq:sdp-dual-simplified}
  q^\star = &\;\min_{y_0,y_1} y_0 +(d-1)y_1\\
  &\textrm{s.t.}\quad y_0 \geqslant 3C_d,\quad y_1\geqslant C_d,\\
  &\quad(y_0-C_d)(y_1-C_d)\geqslant C_d^2.
\end{split}
\end{equation}
If we now set
\begin{equation}
    x_0 = \frac{y_0 - C_d}{\sqrt{d-1}}, \quad x_1= (y_1 - C_d)\sqrt{d-1},
\end{equation}
we arrive at the form
\begin{equation}
\begin{split}\label{eq:sdp-dual-x}
  q^\star = &\;\min_{x_0,x_1} \sqrt{d-1}(x_0 + x_1) + dC_d\\
  &\textrm{s.t.}\quad x_0 \geqslant \frac{2C_d}{\sqrt{d-1}},\quad x_1\geqslant 0,\\
  &\quad x_0x_1\geqslant C_d^2.
\end{split}
\end{equation}
This is straightforwardly minimised at $x_0=x_1=C_d$ if 
\begin{equation}
    C_d \geqslant 2C_d/\sqrt{d-1} \Leftrightarrow \sqrt{d-1}\geqslant 2\Leftrightarrow d\geqslant 5.
\end{equation}
If $d\leqslant 5$ the minimum is attained at
\begin{equation}
    x_0 = 2C_d/\sqrt{d-1},\quad x_1=C_d\sqrt{d-1}/2.    
\end{equation}
These two branches gives us the results stated in the theorem:
\begin{equation}
    \begin{aligned}
        &q^\star =\frac{3}{d+2},  &&d\leqslant5,\\
        &q^\star =\frac{2(d+2\sqrt{d-1})}{(d+1)(d+2)}, \quad &&d\geqslant5.
    \end{aligned}
    \end{equation}
The dual SDP has given us the upper bound on the maximum value.
It remains to be shown that this bound is indeed attained.
We do this by constructing a feasible solution to the primal SDP that attains the bound.

From the construction of the dual problem we look for the optimal $J$ supported on the kernel of $Y\otimes\id-W_0$.
For $d\leqslant5$ we get
\begin{equation}
\label{eq:solution-J1}
\begin{split}
    J_1 = \left(1-\frac{d-1}{4}\right)\ketbra{00}{00} + \frac{1}{4}\sum_{k=1}^{d-1} \ketbra{u_k}{u_k}, \\ \ket{u_k} = \ket{0k}+2\ket{k0}.
\end{split}
\end{equation}
It is straightforward to check that $J_1$ is feasible, i.e. PSD and $\Tr_2J = \id$.
The objective value is
\begin{equation}
\begin{split}
    \Tr W_0J_1&=3C_d\left(1-\frac{d-1}{4}\right) + \frac{9}{4}C_d(d-1) = \\
    &=C_d\frac{3(d+1)}{2} = \frac{3}{d+2}.
\end{split}
\end{equation}
This construction no longer works if $d>5$.
Instead, for $d\geqslant5$, we get
\begin{equation}
\label{eq:solution-J2}
\begin{split}
    J_2 = \frac{1}{d-1}\sum_{k=1}^{d-1} \ketbra{v_k}{v_k}, \\ \ket{v_k} = \ket{0k}+\sqrt{d-1}\ket{k0}.
\end{split}
\end{equation}
One easily checks feasibility and computes the objective value as
\begin{equation}
\begin{split}
    \Tr W_0J_2&=\frac{1}{d-1}\frac{(\sqrt{d-1}+1)^2}{2} \cdot 2C_d(d-1)= \\
    &=C_d(d+2\sqrt{d-1}) = \frac{2(d+2\sqrt{d-1})}{(d+1)(d+2)}.
\end{split}
\end{equation}
This gives $L^\star = q^\star$ as stated.

\bibliography{biblio}

\end{document}